\documentclass[a4paper,12pt]{article}
\pdfoutput=1
\usepackage{test,caption}

\usepackage{xcolor}
\definecolor{pantone}{RGB}{1, 33, 105}

\usepackage{hyperref}
\hypersetup{colorlinks,linkcolor=blue,citecolor=blue,urlcolor=pantone}
\usepackage{doi}

\usepackage[style=ext-authoryear-comp,
sorting=nyt, 
sortcites=false, 
dashed=false, 
maxcitenames=2, 
maxbibnames=99, 
uniquelist=false,
uniquename=false,
giveninits=true, 
useprefix=true, 
natbib, 
date=year 
]{biblatex}

\AtBeginRefsection{\GenRefcontextData{sorting=ynt}}
\AtEveryCite{\localrefcontext[sorting=ynt]}

\DeclareFieldFormat{pages}{#1} 
\renewbibmacro{in:}{\ifentrytype{article}{}{\printtext{\bibstring{in}\intitlepunct}}} 

\DeclareFieldFormat[article,inbook,incollection,inproceedings,patent,thesis,unpublished]{titlecase:title}{\MakeSentenceCase*{#1}} 

\newbibmacro*{atoda:titlelink}[1]{%
  \ifhyperref
    {\iffieldundef{doi}
       {\iffieldundef{eprint}
          {\iffieldundef{url}
             {#1}
             {\href{\thefield{url}}{#1}}}
          {\href{https://arxiv.org/abs/\thefield{eprint}}{#1}}}
       {\href{https://doi.org/\thefield{doi}}{#1}}}
    {#1}}

\DeclareFieldFormat{title}{\usebibmacro{atoda:titlelink}{\mkbibemph{#1}}}
\DeclareFieldFormat
  [article,inbook,incollection,inproceedings,patent,thesis,unpublished]
  {title}{\usebibmacro{atoda:titlelink}{\mkbibquote{#1\isdot}}}

\renewbibmacro*{doi+eprint+url}{}

\usepackage[inline,shortlabels]{enumitem}
\setlist[enumerate,1]{label=(\roman*)}

\usepackage[margin = 1.25in]{geometry}
\usepackage{setspace}
\usepackage{booktabs}

\newcommand{\Mbar}{\bar{M}}

\title{The Estimated Benhabib--Bisin--Luo Model Has No Stationary Wealth Distribution}
\author{Alexis Akira Toda\thanks{Department of Economics, Emory University and Research Institute for Economics and Business Administration, Kobe University. Email: \href{mailto:alexis.akira.toda@emory.edu}{alexis.akira.toda@emory.edu}.}}

\begin{document}
\maketitle

\begin{abstract}
\citet*{BenhabibBisinLuo2019} estimate a model of wealth inequality and social mobility by matching moments of its stationary wealth distribution.
I prove that, at their estimates, this distribution does not exist.
Because the rich consume a vanishing share of their wealth, sufficiently wealthy dynasties grow without bound, and almost every dynasty eventually becomes that wealthy.
Normalizing by aggregate wealth does not help: aggregate wealth grows faster than the wealth of a typical dynasty, so the top 1 percent wealth share converges to 100 percent.
The stationary model moments that they match therefore do not exist.

\medskip


\medskip

\end{abstract}

\section{Introduction}

\citet*[henceforth BBL]{BenhabibBisinLuo2019} estimate a dynastic model by matching US wealth shares and intergenerational wealth mobility.
Agents have constant relative risk aversion (CRRA) utility over consumption with curvature $\sigma$ and warm-glow bequest utility with curvature $\mu$.
BBL note that when $\mu<\sigma$, ``a stationary distribution might not exist'' (p.~1627).
Nevertheless, they estimate the parameters ``by matching the targeted moments generated by the stationary distribution induced by the model and those in the data,'' and they state that their ``quantitative exercise is predicated then on the assumption that the wealth and social mobility observed in the data are generated by a stationary distribution'' (pp.~1627--1628).
Neither the article nor its online appendix establishes the existence of a stationary distribution at the reported estimates.

In this comment, I prove that at the baseline parameter estimates in BBL's Table~4, the stationary wealth distribution that their estimation assumes does not exist (Theorem~\ref{thm:nonexistence}). Because BBL target wealth shares, which are invariant to a common rescaling of wealth, one might hope that relative wealth (individual wealth divided by aggregate wealth) has a stationary distribution even though wealth levels do not. It does not (Theorem~\ref{thm:relative}): at BBL's estimates, aggregate wealth grows strictly faster than individual wealth almost surely.
Thus relative wealth converges to zero almost surely, and the wealth share of any fixed top fraction of the population converges to one.
The argument has three steps.
First, when $\mu<\sigma$, consumption is negligible relative to wealth as wealth grows, so the bequest function inherits the full compounded return on wealth.
Since the estimated gross return on wealth exceeds one in every state, wealth above a threshold grows without bound whatever shocks later generations draw.
Second, a sufficiently long run of high-return, high-earnings states, which occurs almost surely, carries any dynasty above the threshold, so no stationary distribution exists in levels.
Third, return risk makes mean wealth grow faster than the wealth of a typical dynasty.

Nonexistence matters for the estimation.
Without a stationary distribution, the model moments that BBL match to the data are not functions of the parameters alone.
Moments computed from a finite simulation always exist, just as sample moments are finite even when the corresponding population moments do not exist \citep{TodaWalsh2015JPE}.
However, they also depend on the initial distribution and on the number of simulated generations, neither of which is a parameter of the model.
For instance, by Theorem~\ref{thm:relative} the top 1 percent wealth share of the population converges to 100 percent, so its value at any finite horizon reflects when the simulation stops.
The reported top wealth shares therefore cannot be interpreted as stationary or limiting population shares of the estimated model.
BBL also study transitional dynamics in their Section~V, but they describe that exercise as ``a robustness check'' (p.~1628, footnote~11), and the baseline estimates in their Table~4 are obtained by matching moments of the stationary distribution.

I have verified Lemmas~\ref{lem:bounds}--\ref{lem:explosive} and Theorems~\ref{thm:nonexistence}--\ref{thm:relative} in the proof assistant Lean~4 with the Mathlib library.\footnote{The code is available at \url{https://github.com/alexisakira/BBL-lean}. The file \texttt{PaperResults.lean} lists each result with the Lean theorems that prove it and checks that no proof is missing. Lean checks each proof given its formal statement. The file \texttt{ROADMAP.md} explains how the formal statements relate to the paper, including the standard properties of the life-cycle problem in Section~\ref{sec:model} that the formalization takes as given. The repository also contains the Python code that reproduces every number quoted in this comment.}

\section{Model and results}\label{sec:model}

I first describe the life-cycle problem of a single generation, following BBL's Section~I.
Let $Z$ be a finite set of types.
An agent of type $z\in Z$ lives for $T$ periods, earns a gross return $R=R(z)$ on wealth, and receives earnings $(y_0,\dots,y_{T-1})=(y_0(z),\dots,y_{T-1}(z))$, all known at birth.\footnote{BBL denote the earnings profile by $w$; I write $y$ because $w$ is easily read as wealth. Indexing ages by $t=0,\dots,T-1$ preserves BBL's notation $a_0$ for initial wealth and $a_T$ for the bequest (p.~1625), although their recursive problem labels the periods $t=1,\dots,T$ (p.~1626). Their bequest map $a_T=g(a_0;r,w)$ is $g(a,z)$ below, with type $z=(r,w)$. Their budget constraint also differs between the article and the online appendix (footnote~\ref{fn:timing}).}
Given initial wealth $a>0$, the agent chooses consumption $(c_t)_{t=0}^{T-1}$ to solve
\begin{subequations}\label{eq:problem}
\begin{align}
	&\maximize && \sum_{t=0}^{T-1}\beta^{t}u(c_t)+\beta^{T-1}e(a_T)\\
	&\st && a_0=a,\quad a_{t+1}=Ra_t-dc_t+y_t,\quad 0\le c_t\le a_t,
	\quad t=0,\dots,T-1,
\end{align}
\end{subequations}
where $a_t$ is wealth at the beginning of period $t$, $a_T$ is the bequest, $\beta>0$ is the discount factor, $u(c)=c^{1-\sigma}/(1-\sigma)$ is the utility of consumption, and $e(b)=Ab^{1-\mu}/(1-\mu)$ is the warm-glow utility of leaving bequest $b$, with $A>0$ and the logarithmic convention if $\sigma=1$ or $\mu=1$.
The parameter $d\in\set{1,R}$ indicates whether consumption occurs at the end ($d=1$) or at the beginning ($d=R$) of the period.
I allow either timing, which covers both versions of the problem that BBL state.\footnote{\label{fn:timing}Setting $d=1$ gives the problem in BBL's article (p.~1626), where the constraint $c_t\le a_t$ is stricter than a no-borrowing constraint. Setting $d=R$ gives the problem in their Online Appendix~A.1 and replication code, where $a_t$ is cash on hand and $c_t\le a_t$ is the no-borrowing constraint. The code suggests that $d=R$ is intended. The results below hold in either case.}

I maintain the following assumption throughout.

\begin{asmp}\label{asmp:param}
The utility curvatures satisfy $\sigma>\mu>0$. For every type $z\in Z$ and period $t$, the gross return satisfies $R(z)>1$ and earnings satisfy $y_t(z)>0$.
\end{asmp}

Assumption~\ref{asmp:param} holds at BBL's baseline estimates (\S\ref{sec:application}).
Standard arguments show that the utility maximization problem has a unique solution, that optimal consumption is strictly positive, and that the optimal bequest is continuous in initial wealth.
Let $g(a,z)$ denote the optimal bequest $a_T$, which I call the bequest function.

The main step is to bound the bequest function from above and below by functions of initial wealth that are asymptotically linear with slope $R^T$, the gross return compounded over the lifetime.
To state the bounds, define $\theta\coloneqq\mu/\sigma\in(0,1)$, let $q_t\coloneqq dR^{T-1-t}$ be the increase in the bequest from a unit reduction in consumption in period $t$, and define
\begin{equation}
	Y(z)\coloneqq\sum_{t=0}^{T-1} R^{T-1-t}y_t,\qquad
	K(z)\coloneqq A^{-1/\sigma}\sum_{t=0}^{T-1}
	\beta^{-(T-1-t)/\sigma}q_t^{1-1/\sigma}.
	\label{eq:KY}
\end{equation}
Here $Y(z)$ is the value of lifetime earnings compounded to the end of life.
The following lemma states the bounds.

\begin{lem}\label{lem:bounds}
For each $a>0$ and $z\in Z$, the optimal bequest $b=g(a,z)$ satisfies
\begin{equation}
	R^Ta+Y(z)-K(z)b^\theta\le b\le R^Ta+Y(z).
	\label{eq:bounds}
\end{equation}
Consequently, $\lim_{a\to\infty}g(a,z)/a=R(z)^T$.
\end{lem}

\begin{proof}
For $t$, reduce optimal consumption $c_t$ by $\epsilon>0$, holding consumption in all other periods fixed.
This perturbation is feasible for sufficiently small $\epsilon$ because it raises all subsequent wealth.
By optimality, the marginal utility loss from lower consumption is at least the marginal utility gain from raising the bequest by $q_t\epsilon$.
Hence
\begin{equation*}
	\beta^{t}c_t^{-\sigma}\ge\beta^{T-1}q_tAb^{-\mu},
\end{equation*}
which implies $c_t\le (A\beta^{T-1-t}q_t)^{-1/\sigma}b^\theta$. Iterating the budget constraint yields
\begin{equation*}
	b=R^Ta+Y(z)-\sum_{t=0}^{T-1} q_tc_t.
\end{equation*}
Using the bound on $c_t$ and the definition of $K(z)$ gives \eqref{eq:bounds}.
Since $0<\theta<1$ and $b\le R^Ta+Y(z)$, it follows that $b^\theta/a\to0$ as $a\to\infty$.
Dividing \eqref{eq:bounds} by $a$ gives the result.
\end{proof}

The intuition is simple.
Since $\mu<\sigma$, the marginal utility of bequests declines more slowly than that of consumption.
At high wealth levels the consumption share of initial wealth converges to zero ($c_t/a=O(a^{\theta-1})$), so bequests inherit the full compounding of wealth.
\citet{MaTodaWealth} obtain an analogous result, a zero asymptotic marginal propensity to consume, in an infinite-horizon model with wealth preferences.

I now turn to the dynamics of wealth across generations.
Following BBL, the types of successive generations follow a Markov chain $(z_n)_{n\ge0}$ on $Z$ with irreducible transition matrix $P$.
Let $a_n$ denote the bequest of generation $n$, which is the initial wealth of generation $n+1$.
Then
\begin{equation*}
	a_n=g(a_{n-1},z_n).
\end{equation*}
Then $(a_n,z_n)$ is a Markov chain on $(0,\infty)\times Z$.
A stationary distribution is an invariant probability measure of this chain.

To locate the region in which wealth grows, I invert the lower bound in \eqref{eq:bounds}.
For each $z\in Z$, let $h_z(a)$, $a\ge0$, be the unique positive solution of
\begin{equation}
	h_z(a)+K(z)h_z(a)^\theta=R^Ta+Y(z).
	\label{eq:h}
\end{equation}
The map $h_z$ is continuous and increasing, and \eqref{eq:bounds} implies $g(a,z)\ge h_z(a)$ for all $a>0$. Define
\begin{equation}
	\Mbar(z)\coloneqq\sup\set{a>0:(R^T-1)a+Y(z)\le K(z)a^\theta},\qquad
	\Mbar\coloneqq\max_{z\in Z}\Mbar(z),
	\label{eq:Mbar}
\end{equation}
where $\sup\emptyset=0$. Since $R^T>1$ and $\theta<1$, $\Mbar$ is finite. For $a>\Mbar$, $h_z(a)>a$ for every $z$.

The following lemma shows that wealth above $\Mbar$ grows without bound whatever types later generations draw.
Thus $\Mbar$ bounds the support of any stationary distribution.
The proofs of this lemma and of the two theorems below are in Appendix~\ref{sec:proofs}.

\begin{lem}\label{lem:explosive}
If $a_0>\Mbar$, then the sequence $\set{a_n}$ is strictly increasing and diverges to infinity for every realization of types $\set{z_n}$.
Consequently, any stationary distribution is supported on $(0,\Mbar]\times Z$.
\end{lem}

Lemma~\ref{lem:explosive} rules out an unbounded stationary distribution when all returns are positive.
It does not by itself rule out a bounded one.\footnote{For example, take $T=1$, $d=R=1.1$, $y_0=1$, $\sigma=2$, $\mu=1$, and $A=0.1$.
At $a=1$, optimal consumption is $c_0=1$ because $u'(1)>Re'(1)$, so the bequest is 1.
The point mass at 1 is stationary, although wealth above $\Mbar$ diverges.}

To rule out even a bounded stationary distribution, I show that dynasties reach the explosive region with probability one.
The condition compares compounded lifetime earnings $Y(z)$ with the following function of the primitives:
\begin{equation}
	L(z)\coloneqq (1-\theta)K(z)
	\left(\frac{\theta K(z)}{R(z)^T-1}\right)^{\theta/(1-\theta)}.
	\label{eq:L}
\end{equation}
The next theorem, the first main result, establishes nonexistence in levels.
It states that if some type that recurs with positive probability has compounded lifetime earnings exceeding $L$, wealth diverges almost surely.

\begin{thm}\label{thm:nonexistence}
Suppose there is a type $z^*$ such that $P(z^*,z^*)>0$ and
\begin{equation}
	Y(z^*)>L(z^*).
	\label{eq:reach}
\end{equation}
Then $a_n\to\infty$ almost surely from every initial condition, and $(a_n,z_n)$ has no stationary distribution.
Moreover, letting $\varpi$ be the stationary distribution of $(z_n)$, we have
\begin{equation}
	\lim_{n\to\infty}\frac{\log a_n}{n}
	=T\sum_{z\in Z}\varpi(z)\log R(z)>0\quad\text{a.s.}
	\label{eq:rate}
\end{equation}
\end{thm}

In a growing economy, the wealth distribution need not be stationary in levels, but the distribution of relative wealth might be.
Since BBL target wealth shares, a stationary distribution of relative wealth would suffice for their purposes.
Although BBL detrend earnings profiles (footnote~14, p.~1629), they do not formulate their model in terms of relative wealth.
I next show that normalizing by aggregate wealth does not solve the problem.

Consider a unit mass of dynasties whose types and wealth evolve independently according to the Markov chain above, with a common initial distribution.
By the law of large numbers, aggregate wealth equals mean wealth $W_n=\E[a_n]$, and the cross-sectional distribution of wealth equals the distribution of $a_n$.
Let $x_n=a_n/W_n$ denote relative wealth.
Let $D=\diag(R(z)^T)$ be the diagonal matrix of lifetime gross returns, and let $\lambda=\rho(PD)$ be the spectral radius of $PD$.
The following theorem, the second main result, establishes nonexistence in relative wealth.

\begin{thm}\label{thm:relative}
Suppose the conditions of Theorem~\ref{thm:nonexistence} hold, $P$ has strictly positive diagonal entries, and $R(z)$ is nonconstant.
If $0<\E[a_0]<\infty$, then
\begin{equation}
	\lim_{n\to\infty}\frac{\log W_n}{n}=\log\lambda
	>T\sum_{z\in Z}\varpi(z)\log R(z)
	=\lim_{n\to\infty}\frac{\log a_n}{n}\quad\text{a.s.}
	\label{eq:aggregate}
\end{equation}
Consequently, $x_n\to0$ almost surely, although $\E[x_n]=1$ for every $n$.
For every $p\in(0,1)$, the wealth share of the richest fraction $p$ of dynasties converges to one.
\end{thm}

Theorem~\ref{thm:relative} shows that, even after normalizing wealth by its mean, the distribution does not converge to a nondegenerate stationary distribution with mean one.
Instead, the distribution converges weakly to the point mass at zero while any fixed top wealth share converges to 100 percent.

\section{Application to BBL's estimates}\label{sec:application}

BBL's Table~4 reports $\sigma=2$, $\mu=0.5993$, $A=0.0006$, and annual net returns $r\in\set{0.0011,0.0094,0.0258,0.0560,0.0841}$, so that $R=1+r$ in the annual model.
Since $\mu<\sigma$, every gross return exceeds one, and earnings in BBL's Table~1 are positive, Assumption~\ref{asmp:param} holds.
All entries of the return transition matrix (Online Appendix~C.1) and of the earnings transition matrix in the replication package are positive.
Since the two chains are independent, the joint chain is irreducible with positive diagonal entries.
To apply Theorem~\ref{thm:nonexistence}, take $z^*$ to be the highest return state and the top earnings decile in BBL's Table~1.

BBL report a 36-year lifetime and annual discount factor $0.97$.
The replication code uses six periods, each representing six years, with discount factor $1/(1+0.03\times6)$ and earnings in each period equal to the annual earnings for that age bracket in Table~1.\footnote{See \texttt{menufun.m}, \texttt{valfunc.m}, \texttt{solve.m}, and \texttt{sobolrun.m} in \texttt{codes2/3\_Estimation/baseline} of the \href{https://doi.org/10.3886/E113112V1}{replication package}.
The search ranges for returns are consistent with simple annualization, $R=1+6r$.
The exact estimated vector is not included in the package.
The sufficient condition also holds under compound annualization, $R=(1+r)^6$ ($3{,}774>1{,}777$), and for any six-period gross return in the highest return state between $1+6r$ and $(1+r)^6$: allowing in addition for rounding as in footnote~\ref{fn:rounding}, the lower bound there is at least $591$.
The code's consumption floor is $0.001$ (one dollar).
If the floor binds, the bound on consumption in the proof of Lemma~\ref{lem:bounds} still holds at the baseline estimates: its right-hand side is greater than the floor even at the minimum possible bequest $y_{T-1}$.}

Table~\ref{tab:application} evaluates the sufficient condition \eqref{eq:reach} using \eqref{eq:KY} and \eqref{eq:L}.
The condition holds in all three specifications in Table~\ref{tab:application}.
It also holds for all parameter values consistent with rounding of the baseline estimates of $A$, $\mu$, and the highest return.\footnote{\label{fn:rounding}Vary each parameter by half a unit of its last reported digit.
For $a\ge1$ (wealth in thousands of dollars), bound $(R^T-1)a+Y-Ka^\theta$ from below using the smallest $R^T-1$ and $Y$, and the largest $K$ and $\theta$.
Minimizing the resulting expression gives a positive lower bound exceeding $4{,}400$ in the annual model ($d=R$) and $1{,}000$ in the six-period model under simple annualization.
For $0<a<1$, the lower bound $Y-K$ is positive.
The same argument applies to $d=1$ in the annual model.}
Thus Theorem~\ref{thm:nonexistence} implies that no stationary distribution exists at BBL's baseline estimates.

\begin{table}[!htb]
\centering
\caption{Verification of the sufficient condition at BBL's baseline estimates}
\label{tab:application}
\begin{tabular}{lrrr}
\toprule
Model & $Y(z^*)$ & $L(z^*)$ & $\Mbar$\\
\midrule
Annual, $d=1$ (article) & 27,972 & 20,779 & 4,908\\
Annual, $d=R$ (appendix timing) & 27,972 & 22,012 & 4,912\\
Six-period, $R=1+6r$ (code) & 2,928 & 1,731 & 349\\
\bottomrule
\end{tabular}
\caption*{\footnotesize\emph{Notes:} $Y(z^*)$ and $L(z^*)$ are in thousands of dollars; $\Mbar$ is in millions of dollars. The six-period calculations use $d=R$.}
\end{table}

The threshold $\Mbar$ is based on a lower bound for the bequest function, so the true explosive region may begin at lower wealth.
In any case, its size does not affect the conclusion, because the threshold is reached almost surely.

Theorem~\ref{thm:relative} also applies at the baseline estimates, since the joint chain has positive diagonal entries and returns are nonconstant.\footnote{Because returns and earnings evolve independently and $R(z)^T$ depends only on returns, the spectral radius can be computed from the five-state return chain alone: the joint matrix $PD$ is the Kronecker product of the return transition matrix multiplied by $\diag(R^T)$ and the earnings transition matrix.}
Using the return transition matrix in Online Appendix~C.1 (normalizing rows to sum to one to account for rounding), individual wealth grows asymptotically by a factor of about $2.92$ per generation in the annual model by \eqref{eq:rate}, whereas aggregate wealth grows by a factor of $\lambda\approx5.18$.
Under simple annualization in the six-period model, the corresponding factors are $2.61$ and $4.00$.
Thus the asymptotic growth factor of relative wealth is about $0.564$ and $0.651$ per generation, respectively.

\paragraph{Other estimates.}
The problem is not confined to the baseline.
At the estimates with the alternative mobility matrix (Table~12) and with constant earnings (Online Appendix~C, Table~2), Assumption~\ref{asmp:param} also holds.
In the annual model with $d=R$, the sufficient condition \eqref{eq:reach} gives $28{,}519>25{,}214$ and $7{,}485>3{,}557$, respectively, using the highest return together with the top earnings decile or, for constant earnings, the fifth of the ten earnings profiles, which the replication instructions specify.\footnote{The article (p.~1642) describes this counterfactual as using an average earnings path, whereas the instructions in the replication package \citep{BBLReplication} specify the fifth profile. With the mean of the ten profiles, the inequalities are $9{,}113>3{,}557$ in the annual model and $1{,}027>309$ in the six-period model.}
The inequalities also hold under $d=1$ since this timing lowers $K$ when $\sigma=2$.
In the six-period model with simple annualization, the inequalities are $2{,}962>2{,}081$ and $840>309$.

\paragraph{Numerical solution.}
Nonexistence is a property of the economic model, not of its numerical solution.
The replication package \citep{BBLReplication} solves the life-cycle problem on a wealth grid ending at approximately \$10 million.
The transition matrix used to compute a distribution on the grid clips next-generation wealth at the grid boundary, whereas the simulation used for matching moments evaluates the bequest function by linear extrapolation outside the grid.\footnote{See \texttt{codes2/3\_Estimation/baseline/atkinson\_mc.m}.
The clipping line is \texttt{Aprime\_kk = max(min(C,amaxvec),aminvec)}.
The simulation uses 100{,}000 dynasties over 500 generations and pools the last 51 generations across ages.}
The first procedure defines a bounded numerical model; the second computes a distribution after finitely many simulated generations using an extrapolated policy function.
Neither procedure establishes stationarity of the economic model, whose explosion threshold in the six-period version (about \$350 million; Table~\ref{tab:application}) lies far beyond the end of the grid.

\paragraph{Possible remedies.}
Estimating the model from stationary moments requires either restricting the parameter space to values at which a stationary distribution exists or modifying the model.
A natural modification is to allow dynastic wealth to be reset occasionally, for example when a selfish generation consumes all of its wealth and leaves no bequest, as in the model of imperfect altruism of \citet{DuttaMichel1998}.
If in every generation wealth is reset to a fixed level with probability bounded below by a positive constant, a stationary distribution exists by the argument of \citet[Proposition~3]{BeareToda2022ECMA}, because reset creates a positive recurrent atom.
However, wealth shares are well defined only if this distribution has a finite mean, which requires resets to be sufficiently frequent.

\appendix

\section{Proofs}\label{sec:proofs}

\begin{proof}[Proof of Lemma~\ref{lem:explosive}]
Let $h(a)=\min_{z\in Z} h_z(a)$.
If $a>\Mbar$, then $g(a,z)\ge h(a)>a$.
Thus $a_n$ increases strictly and $a_n\ge h^n(a_0)$, where $h^n$ denotes the $n$-fold composition of $h$.
If the increasing sequence $h^n(a_0)$ had a finite limit $\ell$, continuity would imply $h(\ell)=\ell$, contradicting $h(\ell)>\ell$.
Hence $a_n\to\infty$.

Now suppose $(a_n,z_n)$ has a stationary distribution $\pi$ and let $U=(\Mbar,\infty)\times Z$.
Start the chain from $\pi$.
For any $x>0$, stationarity and the first part imply
\begin{equation*}
	\Pr(a_0>x)=\Pr(a_n>x)\ge \Pr((a_0,z_0)\in U,\ a_n>x)
	\to\pi(U).
\end{equation*}
Taking $x\to\infty$ gives $\pi(U)=0$.
\end{proof}

\begin{proof}[Proof of Theorem~\ref{thm:nonexistence}]
Write $R=R(z^*)$, $Y=Y(z^*)$, $K=K(z^*)$, and $L=L(z^*)$.
The strictly convex function $(R^T-1)a+Y-Ka^\theta$ on $[0,\infty)$ attains its minimum at $a=(\theta K/(R^T-1))^{1/(1-\theta)}$, and the minimum is $Y-L>0$.
By \eqref{eq:h}, $h_{z^*}(a)>a$ for all $a\ge0$.
Thus $h_{z^*}^N(0)>\Mbar$ for some finite $N$, by the same increasing-sequence argument as in Lemma~\ref{lem:explosive}.

A finite irreducible Markov chain visits $z^*$ infinitely often almost surely.
At each such visit, the probability of drawing $z^*$ for the next $N-1$ periods is $P(z^*,z^*)^{N-1}>0$.
Applying the strong Markov property at visits separated by at least $N$ periods shows that a run of $N$ consecutive draws of $z^*$ eventually occurs almost surely.
Such a run brings wealth above $\Mbar$ because $g(a,z^*)\ge h_{z^*}(a)$ and $h_{z^*}$ is increasing.
Lemma~\ref{lem:explosive} then implies $a_n\to\infty$ almost surely.
Nonexistence follows since a stationary probability measure would put no mass above $\Mbar$. Finally, Lemma~\ref{lem:bounds} and finiteness of $Z$ imply $\log(a_n/a_{n-1})=T\log R(z_n)+o(1)$ almost surely.
Summing and applying the ergodic theorem for finite irreducible Markov chains yields \eqref{eq:rate}.
\end{proof}

\begin{proof}[Proof of Theorem~\ref{thm:relative}]
Let $G(z)=R(z)^T$ denote the lifetime gross return of type $z$, so that $D=\diag(G(z))$.
By the Perron--Frobenius theorem, there is a vector $v\gg0$ such that $PDv=\lambda v$.
Taking logarithms and using Jensen's inequality gives, for each $z\in Z$,
\begin{equation*}
	\log\lambda+\log v(z)=\log\sum_{z'\in Z}P(z,z')G(z')v(z')
	\ge\sum_{z'\in Z}P(z,z')\log(G(z')v(z')).
\end{equation*}
Multiplying by $\varpi(z)$ and summing over $z$, stationarity of $\varpi$ yields
\begin{equation*}
	\log\lambda\ge\sum_z\varpi(z)\log G(z)=T\sum_z\varpi(z)\log R(z).
\end{equation*}
Equality requires equality in Jensen's inequality for every row because $\varpi\gg0$.
Since $P(z,z)>0$, equality implies $\lambda v(z)=G(z)v(z)$ for every $z$, contradicting the assumption that $R$ is nonconstant.
Hence the inequality is strict and $\lambda>1$.

To characterize aggregate wealth, define $B_n=\E[a_nv(z_n)]$ and let $\mathcal{F}_n$ denote the history of the process through generation $n$.
Since $Z$ is finite and $v\gg0$, $B_n$ and $W_n$ are bounded above and below by positive constant multiples of each other.
The upper bound in \eqref{eq:bounds} and $PDv=\lambda v$ yield
\begin{equation*}
	\E[a_{n+1}v(z_{n+1})\mid\mathcal{F}_n]\le\lambda a_nv(z_n)+C
\end{equation*}
for some finite constant $C$. Taking expectations and iterating gives $B_n=O(\lambda^n)$.

For any $\epsilon\in(0,1)$, Lemma~\ref{lem:bounds} implies that there is a threshold $H>\Mbar$ such that $g(a,z)\ge(1-\epsilon)G(z)a$ for all $a\ge H$ and $z\in Z$.
By Theorem~\ref{thm:nonexistence}, the event $E_m=\set{a_m\ge H}$ has positive probability for some finite $m$.
By Lemma~\ref{lem:explosive}, on $E_m$ wealth remains above $H$ thereafter.
For $n\ge m$, the eigenvector equation and the Markov property give
\begin{equation*}
	\E[\mathbf{1}_{E_m} a_{n+1}v(z_{n+1})]
	\ge(1-\epsilon)\lambda \E[\mathbf{1}_{E_m} a_nv(z_n)].
\end{equation*}
Since $\E[\mathbf{1}_{E_m} a_mv(z_m)]>0$, iteration yields $\liminf_n n^{-1}\log B_n\ge\log((1-\epsilon)\lambda)$.
Taking $\epsilon\downarrow0$ and combining with the upper bound gives $\lim_n n^{-1}\log W_n=\log\lambda$.
The last equality in \eqref{eq:aggregate} follows from \eqref{eq:rate}.
Thus $n^{-1}\log x_n$ converges almost surely to a strictly negative constant.

Finally, fix $p\in(0,1)$ and let $F_n$ be the distribution function of $x_n$ and $F_n^{-1}$ its generalized inverse.
Since $x_n\to0$ almost surely, $\Pr(x_n>\delta)<p$ for every $\delta>0$ and all large $n$.
Therefore the wealth share of the bottom fraction $1-p$,
\begin{equation*}
	\int_0^{1-p} F_n^{-1}(u)\,\diff u,
\end{equation*}
is at most $(1-p)\delta$ for all large $n$.
Since $\E[x_n]=1$, taking $\delta\downarrow0$ shows that the wealth share of the top fraction $p$ converges to one.
\end{proof}

Theorem~\ref{thm:relative} also applies to individual wealth at all ages: by the consumption bounds in Lemma~\ref{lem:bounds}, within-generation wealth at age $t$ is $R^ta+O(a^\theta)$ as initial wealth $a\to\infty$, uniformly across the finitely many types and ages.
For sufficiently large $a$, wealth at each age is therefore bounded above and below by positive constant multiples of $a$, uniformly across types and ages.
The same individual and aggregate growth rates apply at each age and hence to any fixed mixture of ages.

\printbibliography

\end{document}